%% file: main.tex
\documentclass[preprint,journal]{vgtc}
\preprinttext{This is a preprint version of an article that is to appear in IEEE Transactions on Visualization and Computer Graphics.}
\usepackage{amsmath}
\usepackage{amssymb}
\usepackage{taskicons}

\onlineid{0}

\vgtccategory{Research}

\vgtcpapertype{application}

\title{BioSET: Interactive Visual Analysis of Biomarker Co-localization \\in Large Multi-Volume Tissue Data}

\author{%
  \authororcid{Chahat Kalsi}{0009-0001-9603-0217}$^{1, \ast}$,
  \authororcid{Hossein Fathollahian}{0009-0001-1171-6886}$^2$,
  \authororcid{Luca Reichmann}{0009-0002-1041-2693}$^3$,
  \authororcid{Sophia Gaupp}{0009-0002-9020-3460}$^4$,
  \authororcid{Yuancheng Shen}{0009-0003-3490-6409}$^1$,
  \\
  \authororcid{Aleksandra Shabanova}{0000-0002-7231-5859}$^8$,
  \authororcid{Ada Junquera}{0009-0003-2795-2685}$^8$,
  \authororcid{Angéla Szabó}{0009-0008-0743-7893}$^{10}$,
  \authororcid{Alfredo Rodríguez}{0000-0002-1072-8631}$^9$,   
  \authororcid{Tuulia Vallius}{0000-0002-3006-4887}$^7$,
  \\
  \authororcid{Meri Rogava}{0000-0002-0314-5323}$^6$, 
  \authororcid{G. Elisabeta Marai}{0000-0002-7212-9669}$^2$,
  \authororcid{Michael Krone}{0000-0002-1445-7568}$^5$,   
  \authororcid{Saeed Boorboor}{0000-0001-6644-5983}$^2$,  
   and 
  \authororcid{Robert Krüger}{0000-0002-6468-8356}$^{1, \ast}$
}
\authorfooter{
  \item[]
  \vspace{-0.64em}
  \hspace*{-1.1em}
  \begin{minipage}[t]{\columnwidth}
    \setlength{\parindent}{0pt}%
    \setlength{\leftskip}{0pt}%
    $^{1}$New York University, USA. $^\ast$E-mail: robert.krueger@nyu.edu; 
    $^{2}$University of Illinois Chicago, USA; 
    $^{3}$University of Tübingen, Germany; 
    $^{4}$Technical University of Munich, Germany; 
    $^{5}$Stuttgart Technical University of Applied Sciences, Germany; 
    $^{6}$Zucker School of Medicine at Hofstra/Northwell, USA; 
    $^{7}$Harvard Medical School, USA; 
    $^{8}$University of Helsinki, Finland; 
    $^{9}$Universidad Nacional Autónoma de México, Mexico; 
    $^{10}$Instituto Nacional de Pediatría, Mexico.
  \end{minipage}
  \vspace{0.5em}
  
}
\abstract{%
\input{0_abstract}
}

\keywords{Biomedical Visualization, Scientific Visualization, Volume Rendering, Vision Language Models, 3D Microscopy}

\teaser{
  \centering
  \includegraphics[width=1\linewidth]{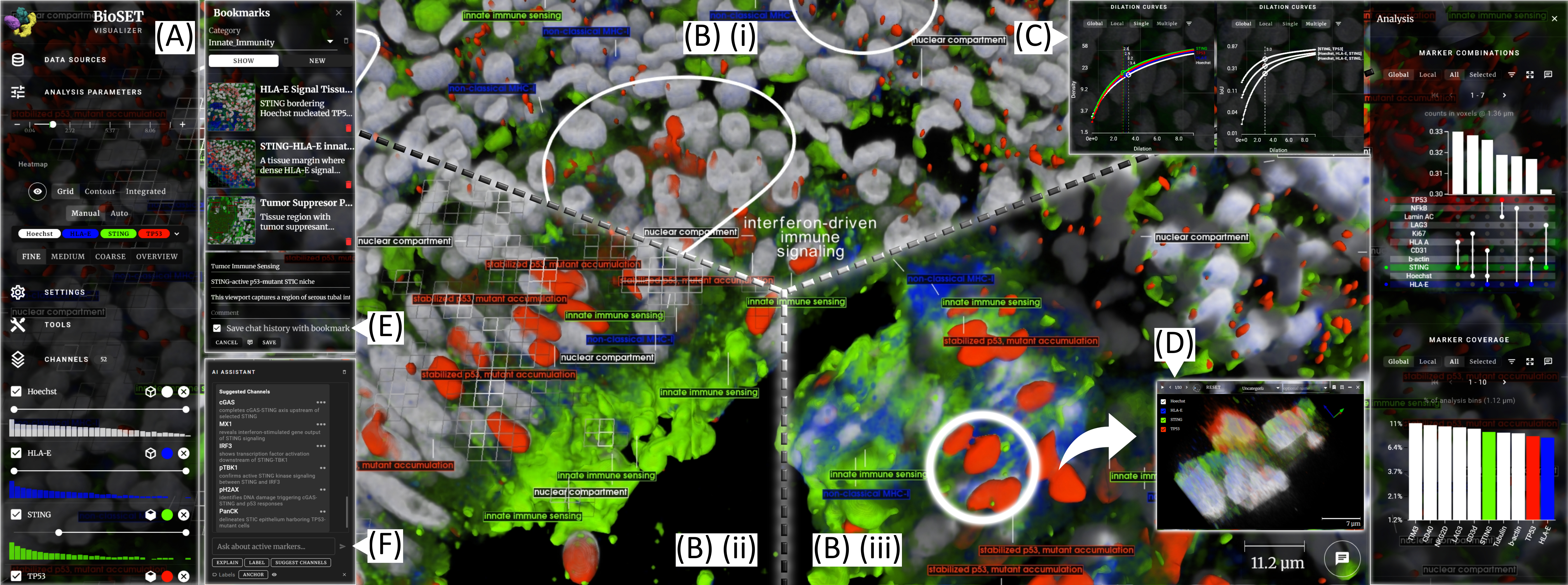}

  \vspace*{-1mm}
  \caption{
  	Overview of BioSET. 
    \textbf{(A)}~Sidebar for settings, data and channel selection.
    \textbf{(B)}~ROI guidance using \textbf{(i)} contours, \textbf{(ii)} grid, and \textbf{(iii)} co-localization enhancing volume rendering, with VLM-generated labels embedded in a hybrid volume and surface rendering of 4 channels.
    \textbf{(C)}~Global or viewport-local summaries of marker combinations, expression, and overlap using UpSet, bar, and line plots.
    \textbf{(D)}~Optimal-view for region under lens.
    \textbf{(E)}~AI-assisted ROI bookmarks.
    \textbf{(F)}~AI-assistance suggesting channels based on current view.
  }
  \label{fig:teaser}
}

\graphicspath{{figs/}{figures/}{pictures/}{images/}{./}} 

\usepackage{tabu}                      
\usepackage{booktabs}                  
\usepackage{lipsum}                    
\usepackage{mwe}                       
\usepackage{color,soul}
\usepackage{comment}

\usepackage{mathptmx}                  

\usepackage[T1]{fontenc} 
\usepackage{relsize}     

\AtBeginDocument{
  \spaceskip=0.9\fontdimen2\font plus 0.60\fontdimen3\font minus 1.40\fontdimen4\font
}

\makeatletter
\renewcommand\subsubsection{\@startsection{subsubsection}{3}{\z@}%
  {-1.5ex \@plus -0.5ex \@minus -.2ex}
  {0.2ex \@plus .1ex}
  {\normalfont\normalsize\sffamily}}
\makeatother

\makeatletter
\renewcommand\section{\@startsection{section}{1}{\z@}%
  {-2ex \@plus -1ex \@minus -.2ex}
  {0.42ex \@plus .12ex}
  {\reset@font\normalsize\sffamily\bfseries\scshape\vgtc@sectionfont}}

\renewcommand\subsection{\@startsection{subsection}{2}{\z@}%
  {-1.8ex \@plus -1ex \@minus -.2ex}
  {0.38ex \@plus .12ex}
  {\reset@font\normalsize\sffamily\bfseries\vgtc@sectionfont}}
\makeatother

\renewcommand{\manuscriptnotetxt}{}
\begin{document}


\firstsection{Introduction}

\maketitle

\input{1_intro}
\section{Related Works}
\input{relatedwork2}

\section{Domain Data to Task Abstraction}
\label{sec:data}
\input{3_data_task_abstraction}

\section{BioSET Workflow}
\label{sec:workflow}

\input{4_workflow}

\section{Preprocessing}
\label{sec:preprocessing}
\input{5_preprocessing}

\section{Visual Analysis Approach}
\label{sec:visualanalysis}
\input{6_visualanalysis}

\section{Implementation}
\label{sec:implementation}
\input{7_implementation}
\section{Evaluation}
\label{sec:evaluation}
\input{evaluation}

\subsection{Biological Validation}
\label{sec:biological_validation}
\input{8_biological_validation}

\subsection{User Study}
\label{sec:userstudy}
\input{8_user_study}

\subsection{Case Studies}
\label{sec:casestudies}
\input{9_case_studies}


\section{Limitations and Future Work}
\label{sec:limitations}
\input{9_limitations}

\section{Conclusion}
We presented BioSET, an interactive visualization approach for high-resolution, TB-scale, volumetric tissue data with many channels.
BioSET's set-based approach preserves biomarker morphology while capturing overlaps and proximity-based relationships, distinguishing it from methods that rely on simplified distance measures or fixed-radius spherical cell models.
It ensures optimal views—transitioning seamlessly from a broad overview to granular detail—while providing the explanations necessary for informed reporting.
Domain expert evaluation and hands-on user studies found our approach intuitive and effective for navigating large high-dimensional tissues.
As imaging technologies evolve to produce even larger datasets with more channels, higher resolutions and thicker tissue sections, we hope BioSET serves as the open-source tool for their analysis and paves the way for cutting edge cancer research, advanced therapy and increased life expectancy.


\acknowledgments{
This material is based upon work supported by the National Science Foundation under Award Nos. 2543389 and 2618093.
It was also partially funded by the Deutsche Forschungsgemeinschaft (DFG, German Research Foundation) -- Project number 568853044, by the NYU Discovery Research Fund for Human Health Planning Award A25-0961, by NIH NCI R01CA258827, NIH UG3TR004501, NSF CNS-2320261, and the UIC Institute for Health Data Science Research.
The authors thank C. Yapp, T. Kader, A. J. Nirmal 
and others at Harvard Medical School for acquiring and publishing the datasets used in this article.
}

\bibliographystyle{abbrv-doi-hyperref}

\bibliography{template}

%

\end{document}

%% file: 0_abstract.tex
We present BioSET, a set-based visual analytics approach for exploring and analyzing terabyte-scale biological multi-volume tissue data at cellular resolution. Advances in 3D immunofluorescence microscopy enable detailed observation of protein biomarkers that reflect cellular functions. Regions where these biomarkers co-localize can reveal cellular interactions and mechanisms underlying diseases such as cancer. BioSET enables the analysis of these co-localizations through visual guidance methods integrated with scalable, interactive multi-volume visualization. Our workflow 
quantifies intersections of biomarkers across spatial scales, from direct overlap to broader neighborhoods, and presents them through two complementary approaches: UpSet plots summarize marker expressions and co-localizing marker sets, while spatial visual cues embedded in the volume guide users to the corresponding regions of interest (ROIs). A user-steered lens can display optimal viewing angles of an ROI, maximizing co-localization clarity.
To enrich these regions with semantic context and assist users in interpretation, BioSET queries vision-language models (VLMs) that evaluate the scene to generate two forms of textual output: labels rendered directly into the volume, and reports for bookmarked ROIs. We validate our approach through 
hands-on user studies that evaluate the guidance functionality, case studies with domain experts on cancerous tissues, biological validation through comparison with published findings and a VLM ablation study.

%% file: 1_intro.tex
Many biological processes, such as disease progression and immune response, 
 are reflected in interactions among cells within specific complex tissue microenvironments.
Characterizing how these interactions are organized across tissue and cellular scales is therefore central to understanding tissue function and disease mechanisms. In cancer, the spatial arrangement of tumor and immune cells can reveal evidence about immune activity, tumor progression, and therapeutic response.

Two advances have substantially expanded the study of such phenomena. First, multiplex immunofluorescence (IF) imaging, such as CyCIF~\cite{lin_cyclic_2016}, enables the simultaneous measurement of multiple biomarkers in a single tissue specimen, thereby characterizing cellular identity, state, and function~\cite{yapp_highly_2025} as well as cell-cell interactions~\cite{morth_cell2cell_2025}. Second, imaging pipelines now support high-res volumetric acquisition at subcellular resolution. They advance tissue analysis beyond flattened 2D sections to direct investigation of inherently 3D biological organization. However, this creates a substantial visualization challenge: domain scientists must navigate large, multi-channel 3D tissue volumes to detect biomarker relationships that may be sparse and localized at scales far smaller than the tissue itself, making them difficult to find.

Existing approaches often reduce spatial biology to simplified quantitative single-cell summaries, such as average marker intensities~\cite{theart_improved_2018, zhao2026loom}, centroid distances~\cite{
morth_cell2cell_2025,fathollahian2026congat}, or pairwise proximity measures~\cite{warchol_visinity_2023, morth_cell2cell_2025}. While informative, these abstractions can obscure higher-order and shape and scale-dependent spatial relationships among biomarkers. Visualization tools tend to emphasize either scalable rendering~\cite{allencell2020agave, lekschas2019pattern} or downstream analysis~\cite{lange_loon_2022, keren_structured_2018}, 
but rarely integrate both with the guidance needed to navigate large volumetric search spaces efficiently. Consequently, identifying biologically meaningful regions of interest (ROIs), establishing why they matter, and preserving them for subsequent validation and communication remain labor-intensive tasks.

To address these challenges, we present BioSET, 
a visual analytics approach for exploring biomarker co-localization in large multi-volume 3D tissue data. Our core contribution is \textbf{\emph{a visual guidance approach centered on spatial intersections of biomarker sets}}. 
This is enabled by \emph{a holistic volume data processing pipeline} 
that computes sets of spatially co-localized and adjacent markers.
Analysis of these sets is realized through \emph{a guided expert-in-the-loop workflow} within the BioSET interface. This workflow integrates scalable volume visualization with overview-to-detail spatial analysis, allowing experts to progressively refine their focus from the broader tissue-scale architecture down to localized microenvironments. To enable this progression, UpSet plots highlight prominent co-localized markers in the tissue. Hierarchical grids, contours, or rendering-based guidance mechanisms then spatially locate them. 
To facilitate detailed examination of these ROIs, BioSET provides \emph{ROI inspection and interpretation techniques}, including an optimal-view lens that ranks candidate viewpoints based on the Shannon entropy of channel-wise visibility, and supports interpretation through adaptive in-scene label placement. 
Beyond visual exploration, BioSET supports \emph{interpretation, provenance, and communication} within the same analytical workflow. AI assistance is grounded in the current analysis state to support semantic queries, plot explanations, channel recommendations, and contextual descriptions of identified ROIs. To preserve analytical provenance, users can also bookmark findings into interactive reports.

We have designed BioSET in close collaboration with cancer scientists. 
We evaluate it through biomedical case studies and a user study conducted with domain experts on different cancerous tissue samples.
Our results confirm that BioSET effectively supports typical user tasks and was rated as useful by domain experts.

%% file: relatedwork2.tex
\noindent\textbf{Scalable Multi-Volume Visualization:}
Sarton et al.~\cite{sarton2023state} surveyed scalable volume visualization, updating the 2015 GPU-focused report by Beyer et al.~\cite{beyer2015starvolvis}. 
Their survey emphasizes direct volume rendering and CPU-based methods, 
highlighting adaptive mesh refinement, and compressed and neural data representations. 
Structured hierarchical file formats facilitate scalable multi-resolution, multi-volume rendering,
as they partition massive datasets into smaller, searchable chunks across multiple resolution levels~\cite{moore2023ome}.
Spatial indexing structures like Residency Octrees~\cite{herzberger2024residency} further optimize rendering flexibility and speed. 
%
Consequently, these ideas underpin professional software.
Para\-View~\cite{ahrens2005paraview} is a domain-agnostic visualization platform. Arivis~\cite{arivis_ag_arivis_nodate}
and Imaris~\cite{bitplane2024imaris} are biomedically focused. They offer scalable hybrid volume- and surface-rendering modes with a strength in producing cinematic animations. 
Competitive open-source platforms include web-based tools like Avivator~\cite{manz2022viv} and desktop environments like 
Agave~\cite{allencell2020agave} 
and MoBIE~\cite{pape2023mobie}.

Likewise, BioSET supports multi-resolution, multi-volume, and surface rendering in an extendable, open-source, web-based environment.

\vspace{0.5em}
\noindent\textbf{Spatial Navigation and Guidance:}
Navigating rendered multi-volumes requires structured guidance due to their extreme spatial scale and high dimensionality.
Following the taxonomy of Ceneda et al.~\cite{ceneda2016characterizing}, guidance is categorized into orienting via visual cues, directing through navigable alternatives, and prescribing by automatically generating optimal views. 
Kong et al.~\cite{kong_internal_2017} present design implications for visual cues that guide user attention.
ScalableInsets~\cite{lekschas2019pattern} and Scope2Screen~\cite{jessup_scope2screen_2022} overlap 2D scenes with ROIs as such visual cues (orienting) that serve as waypoints (directing). 
%
View optimization typically ranks candidate views using entropy~\cite{bordoloi2005view,vazquez_viewpoint_2002}, information channel models~\cite{ruiz2010viewpoint}, or feature-clustering to identify salient structures~\cite{
viola2006importance, kim2006saliency}. 
Newer approaches model interaction costs to quantify data navigability~\cite{hu2022viewpoint}.
Beyond overlaying visual cues, these techniques modulate volume gradients and luminance to emphasize ROIs or features contextually~\cite{bruckner2006illustrative,viola2006importance}. 
Modern frameworks incorporate user intent, 
via eye-tracking~\cite{beristain2012volume} and attention-driven deep learning (DL)~\cite{li2025attention} to highlight target regions. 

BioSET offers a spectrum of guidance mechanisms, from subtle visual cues to direct viewport control in later stages. Notably, none of the existing frameworks address these unified guidance challenges within massive, multi-volumetric environments.

\noindent\textbf{Co-Location Analysis and Set Visualization:}
Analyzing the spatial co-occurrence and overlap of multiple attributes within multi-channel datasets is foundational to spatial data analysis~\cite{fuchs2009visualization}. Co-location analysis methods typically categorize spatial alignment into intensity-, overlap-, and object-based frameworks to balance mathematical rigor with geometric interpretability. 
Intensity-based approaches quantify 
signal relationships through (Pearson) correlation metrics and automated thresholding variations~\cite{costes2004automatic}. 
Overlap-based metrics such as the Manders Coefficient~\cite{manders1993measurement} instead measure the physical proportion of intersecting signal coincidences. 
Moving beyond dense voxel intensities, object-based methods analyze discrete segmented structures by leveraging geometric features—such as volumetric intersections, morphological boundaries, and centroid-based proximity networks—to characterize the spatial organization and interactive boundaries of discrete spatial assemblies.
Early set visualization techniques utilize implicit surfaces~\cite{collins2009bubblesets} to delineate set boundaries around objects. As biomarker counts increase, traditional spatial overlays and Venn-like representations~\cite{alsallakh2014visual} become visually cluttered. Hence, abstract, matrix-based representations like UpSet~\cite{lex_upset_2014} decouple set relationships from their spatial context to improve scalability. However, this approach separates abstract intersections from their physical location. BioSET bridges this gap with a linked UpSet plot~\cite{roberts2007coordinated} that highlights the corresponding tissue regions.

\vspace{0.3em}
\noindent\textbf{AI-based Textual Explanations for Spatial Visualization:} 
Research by Segel and Heer~\cite{segel2010narrative} and Borkin et al.~\cite{borkin2015beyond} has demonstrated that digital narrative hooks and written summaries improve users' ability to recognize and understand data patterns in visual interfaces. Explicit wording in a title or label acts as a visual ``pointer,'' steering user attention toward the most relevant parts of a complex dataset~\cite{hullman2011contextifier}. 
With generative AI, natural language integration has shifted toward automated explanation generation. 
Frameworks like TextVista~\cite{rajabiyazdi2024textvista} feature NLP-enriched text analysis, including sentiments, relationships and anomalies in texts with temporal references. 
DataWeaver~\cite{fu_dataweaver_2025} supports data-driven storytelling with vis-to-text and text-to-vis composition, including deictic referencing, LLM-based narratives and visualization recommendations.

In 3D layouts, automated textual enrichment must remain legible during navigation. Dynamic label placement techniques utilize elastic beam algorithms~\cite{wei2025label}, force-directed logic, text scaffolds\cite{cipriano2008text, ali2005label}, and depth-aware billboarding \cite{bobak_temporally_2020} 
to prevent overlap while signaling spatial depth through transparency gradients. 
Finally, advanced generative frameworks utilize hypergraph-driven fusion to automatically anchor semantic descriptors to complex spatial layouts and multidimensional proximity networks~\cite{zhang_hypergraph-driven_2025}.
Unlike existing static overlays, 
BioSET adapts these layouting principles to dynamically integrate VLM-based explanations directly within the active 3D volume.


\vspace{0.3em}
\noindent\textbf{Visual Analytics of Multiplex Tissue Imaging Data:}
Early multiplex imaging viewers such as ImageJ~\cite{schneider2012nih} and Pathviewer~\cite{saunders2020pancreatlas} focused on flexible display of two-dimensional tissue slices through pseudocoloring of the image channels, along with global thresholding, manual segmentation, and ROI labeling.
To unify historically fragmented preprocessing, pipelines like MCMICRO~\cite{schapiro2022mcmicro} standardized 
image processing and single-cell expression quantification into structured tables. Interactive tools relate these statistics back to the image~\cite{sofroniew2022napari,keller2025vitessce}, for quality control~\cite{baker2024quality}, cell-typing~\cite{krueger2019facetto}, and neighborhood analysis~\cite{somarakis2019imacyte,warchol_visinity_2023}.

Recent higher-resolution imaging technologies reveal finer, intricate subcellular details that traditional tabular analyses cannot capture, as they oversimplify cells as mere coordinate points.
Representation learning frameworks like MORPHEUS~\cite{baker2025morphology}, PANTHER~\cite{song2024morphological}, and CANVAS~\cite{tan_characterization_2024} operate directly on the image and derive prominent visual features. 
However, interpreting results can be challenging, and existing approaches focus on 2D data.
To retain interpretability, some tools rely on classical image-based metrics. Applications range from dense intensity overlaps~\cite{cordelieres2008jacop} and geometry of isolated subcellular shapes~\cite{rizk2014segmentation, helmuth2010beyond} to co-localization calculated within user-defined volumes~\cite{chen2024coloczstats} 
or line-profile integrations between centroids~\cite{morth_cell2cell_2025}. 
Yet, these approaches remain constrained to small volume data and simplified structural assumptions. Imaris~\cite{bitplane2024imaris} and Arivis~\cite{arivis_ag_arivis_nodate} overcome spatial scalability restrictions and are actively used to characterize immune responses in cancer~\cite{nirmal_spatial_2022, lin2023multiplexed}, but they remain restricted to user-selected channel pairs. 
Moreover, they utilize color to display intersections, an already exhausted visual channel.  
When patterns are derived, 
Biomedical VLMs~\cite{takeda2026medical} can provide textual explanations.
To guarantee medical accuracy and terminology, recent frameworks ground outputs using medical ontologies~\cite{wang2024finetuning} and knowledge graphs~\cite{yan2024knownet}. 
Zhang et al.~\cite{zhang_hypergraph-driven_2025} focus on another challenge: to prevent the interpretation of local pixels, spatial coordinates are first mapped in networks describing cellular neighborhoods.

BioSET goes beyond this: it computes co-localization and adjacency sets for all possible channels, proposes advanced rendering methods for visual guidance, leading users to the most relevant combinations, and embeds AI-generated explanations into the visual scene.

%% file: 3_data_task_abstraction.tex

\begin{figure}[tbp]
    \centering
    \includegraphics[width=\linewidth]{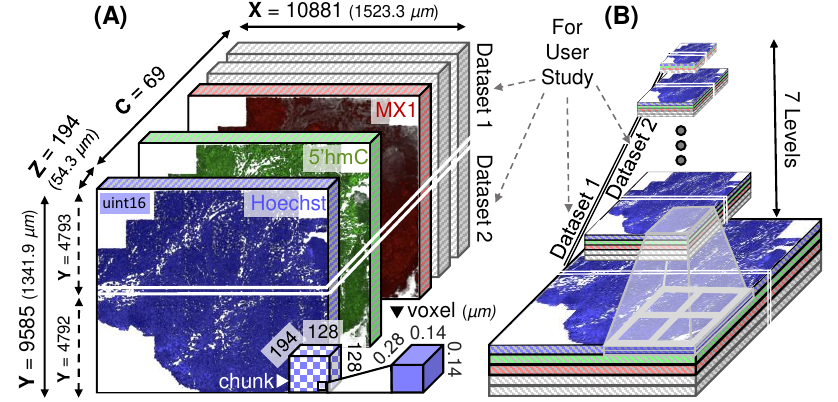}
    \vspace{-2em}
    \caption{Example CyCIF tissue image stored as Zarr (2.9\,TB uncompressed). \textbf{(A)} Multi-volume dimensions and structure. 
    \textbf{(B)} Pyramid representation with 2× isotropic downsampling per level via mean pooling. Data was split into halves for user studies, indicated by white lines.
    \vspace{-2em}}
    \label{fig:dataset}
\end{figure}

BioSET's tasks were initially informed by our contributions to the \emph{Bio+MedVis Challenge}~\cite{kalsibioset,fathollahianattention} held at the 2025 
\emph{IEEE VIS Conference}, which called for 
visualization methods 
for interpreting multi-volume tissue imaging data. 
We consulted with domain collaborators, 
including researchers involved in imaging and analyzing these tissue samples~\cite{nirmal_spatial_2022}, to refine our preliminary work, 
and translate their higher-level goals into analytical tasks aligned with domain workflows. 
Following the problem characterization phase of the design study methodology by Sedlmair et al.~\cite{sedlmair2012design}, we first establish the foundation of the data format and terminology. This serves as a basis for our goal and task analysis, which we define using the multi-level typology of Brehmer and Munzner~\cite{brehmer2013multi}.

\subsection{Multi-volume Tissue Imaging Data}
We use tissues from cancers of different human organs, including melanoma samples~\cite{nirmal_spatial_2022} extracted from the skin and a serous tubal intraepithelial carcinoma (STIC) sample~\cite{kader_multimodal_2025} extracted from the fallopian tube. 
These tissues were imaged using 3D CyCIF
~\cite{yapp_highly_2025}, which repeatedly stains tissue with fluorescent dyes to highlight different proteins.

\begin{figure}[t]
    \centering
    \includegraphics[width=\linewidth]{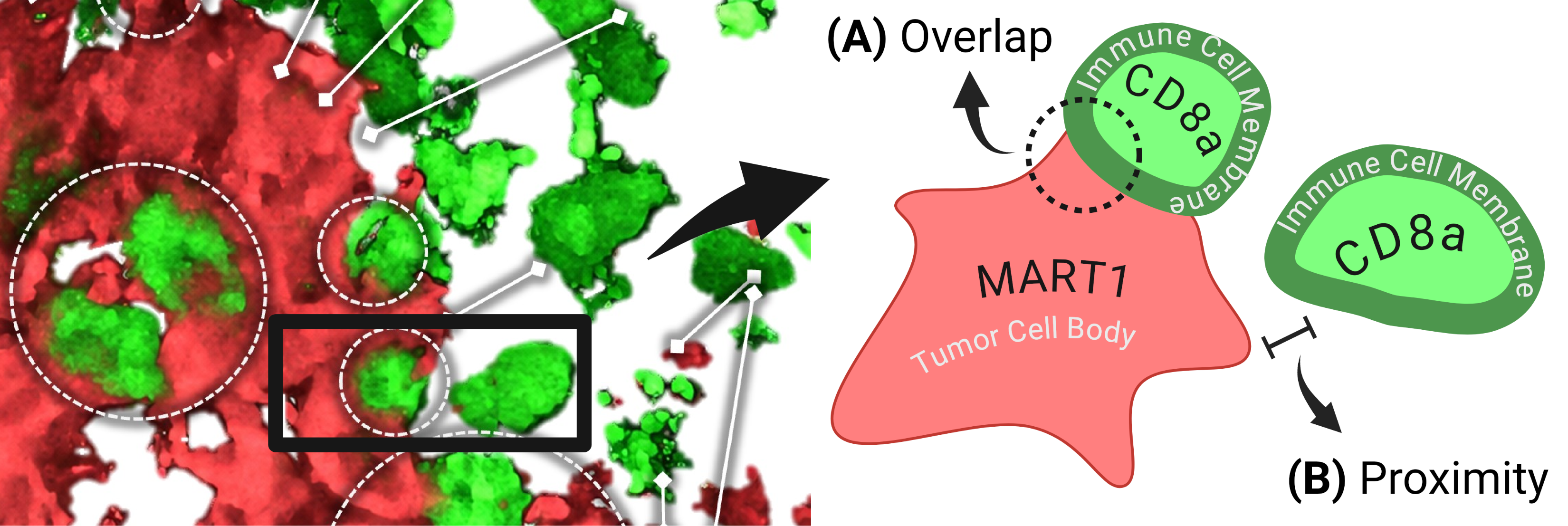}
    \vspace{-1.5em}
    \caption{Biomarkers reveal cell types and interactions. Here, \textit{MART1} and \textit{CD8a} identify tumor and immune cells. Immune-tumor interactions can be inferred from \textbf{(A)} marker overlap (circles) or \textbf{(B)} proximity (lines). 
    \vspace{-2.0em}}
    \label{fig:colocation}
\end{figure}

\vspace{0.5em}\noindent\textbf{Data Terminologies.} Multiplexed 3D imaging represents tissue as a set of spatially aligned volumetric channels, each corresponding to a measured biomarker. \emph{Biomarkers} are measurable indicators, in this case proteins.
A \emph{cell} is a spatially localized tissue unit characterized by its biomarker profile. \emph{Co-localization} describes the occurrence of multiple biomarkers within the same cell or spatial neighborhood. An \emph{interaction} instead refers to a spatial relationship between nearby cells in the tissue microenvironment (Fig.~\ref{fig:colocation}). Crucially, co-localized combinations of biomarkers are significant~\cite{lin_cyclic_2016, lin2023multiplexed,yapp_highly_2025}, as they can inform the interpretation of cell identities (tumor and immune cells, Fig. \ref{fig:colocation}), states (\emph{exhausted} immune cells in Case Study I (Sec.~\ref{cs1})) and functions (\emph{regulatory} immune cells, Case Study II (Sec.~\ref{sec:case_study_2})), while their spatial organization can suggest cell--cell interactions (immune--tumor interaction; Fig. \ref{fig:colocation}).

\subsection{Domain Goals}
\label{sec:goals}
We synthesized the discussions with our domain collaborators into two main scientific goals:

\vspace{1mm}
\noindent\textbf{G1: Characterizing Spatial Composition of Microenvironments.}
\noindent The first objective is to characterize the local microenvironments that form within a tissue. This involves identifying the specific protein marker distributions that define these regions and determining how these molecular components are composed to form distinct functional neighborhoods.

\vspace{1mm}
\noindent\textbf{G2: Resolving (Sub)cellular Structure and Morphology.}
\noindent The second objective is to resolve interactions and internal protein organization at a (sub)cellular level. By analyzing the presence, ``shape'', and distribution of proteins within and between cells, researchers can identify functional states and signaling pathways that serve as potential therapeutic targets.


\begin{figure*}[t]
    \centering
    \includegraphics[width=\textwidth]{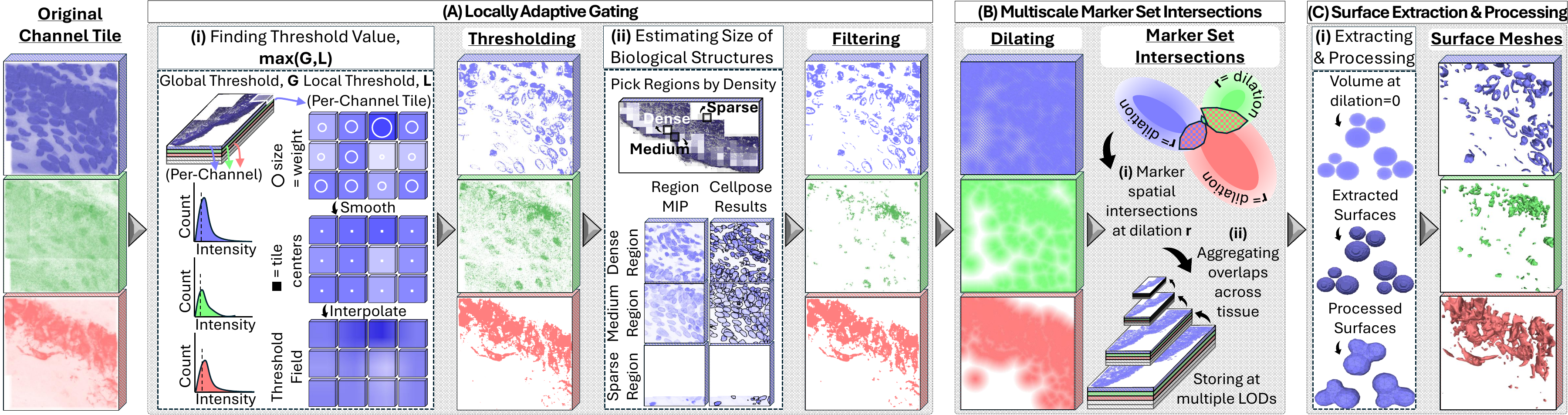}
    \vspace{-2em}
    \caption{BioSET preprocessing pipeline. \textbf{(A)} Adaptive thresholding and structure-size estimation. \textbf{(B)} Dilation-based marker intersections, aggregated across tissue and stored at multiple resolutions. \textbf{(C)} Surface extraction and processing.}
    \label{fig:preprocessing-workflow}
    \vspace{-1.5em}
\end{figure*}

\subsection{Analysis Tasks}
From the high-level domain goals, we identified six technical tasks:

\vspace{1mm}
\noindent\textbf{\task{1}: Detect Biomarker Co-Localization.}
A central component of tissue characterization involves detecting ROIs expressing specific protein markers and analyzing their co-localization--an overlap that frequently reveals underlying biological functions (G1).

\vspace{1mm}
\noindent\textbf{\task{2}: Gain Overview of ROIs at a Global Scale.}
Given the large tissue area, the system must assist users in identifying prominent protein combinations and their spatial distributions. Mapping these molecular signatures across discrete regions should yield a high-level summary of key patterns at a glance. This requirement ensures users can quickly locate and prioritize biologically relevant areas for investigation (G1).

\vspace{1mm}
\noindent\textbf{\task{3}: Drill-Down to ROIs on the Cellular Level.} The objective is to resolve subcellular details invisible at broader scales. This requires a guided transition from an initial overview through intermediate cellular structures to the subcellular level. Users need to examine protein markers and spatial relationships to confirm functional cellular interactions (G2).

\vspace{1mm}
\noindent\textbf{\task{4}: Propose and Audit Explanations.} High-dimensional imagery makes it difficult for users to manually interpret the variety of complex spatial patterns. The workflow should therefore assist the user in interpreting the data and ensure that the generated characterizations are both comprehensive and expert-validated (G1, G2).

\vspace{1mm}
\noindent\textbf{\task{5}: Catalog Significant Observations.} Given the complexity of large-scale tissue samples, accurate characterization demands a method for recording significant observations and their locations. Storing these findings with annotations ensures spatial traceability of discovered patterns and their characterization (G1, G2).

\vspace{1mm}
\noindent\textbf{\task{6}: Extract and Disseminate Results.} Users need to be able to export their findings for downstream analysis and scientific communication in publications and presentations. This includes visualizations and annotations that clearly communicate patterns (G1, G2).



%% file: 4_workflow.tex
To enable tasks \textbf{\task{1}--\task{6}}, BioSET follows a staged workflow from data transformation to guided analysis and reporting. 
It begins with preprocessing (Sec.~\ref{sec:preprocessing}), where raw multi-volume tissue data is converted into hierarchical multiscale co-localization statistics (\task{1}). 
This data is then visualized through hybrid volume and surface rendering (Sec.~\ref{sec:hybrid_rendering}). Users are guided to ROIs by coordinated plots and hierarchical guidance approaches (\task{2}, \task{3}, Sec.~\ref{sec:ROI_guidance}). An optimal-view lens highlights biomarker combinations within the ROI (\task{3}, Sec.~\ref{sec:optimal_view}), complemented by VLM assistance that suggests labels to help interpret them (\task{3}, \task{4}). 
Findings can be bookmarked and exported for provenance, reporting, and communication (\task{5}, \task{6}, Sec.~\ref{sec:reporting}).

%% file: 5_preprocessing.tex

BioSET preprocesses each biomarker channel to identify foreground signals and 
quantify their spatial overlap or proximity \textbf{(\task{1})}. Parameter sensitivity 
is discussed in the supplementary materials, Sec. 2.

\subsection{Locally Adaptive Gating}
\label{sec:denoising}
Before measuring co-localization, we identify voxels with effective biomarker signal in each channel 
to obtain regions 
that can later be used to detect spatial relationships.


\vspace{0.5em}
\noindent\textbf{Thresholding.} While deep learning methods can 
segment the nuclear channel (Fig.~\ref{fig:preprocessing-workflow}A-ii), the diverse morphologies and intensity distributions across biomarkers motivate our use of intensity thresholding, a well-established approach for biomarker segmentation~\cite{tamal_intensity_2020}. In IF imaging, a single global threshold per channel cannot adapt to spatially varying background, an issue further accentuated by the mosaic acquisition~\cite{lin_cyclic_2016}, which can introduce intensity variations across the tissue. Consequently, thresholding per tiled image is also unreliable, as simple techniques based on bimodal fore-/background assumption can become unstable in regions 
such as sample edges (e.g., the \textit{Sparse Region} in Fig.~\ref{fig:preprocessing-workflow}A-ii). 

We therefore combine a spatially varying local threshold with a global per-channel intensity floor (Fig. \ref{fig:preprocessing-workflow}A).
Both are found by (i) computing a maximum intensity projection (MIP) to yield a cleaner background-signal separation than the raw 3D intensity distribution, and (ii) threshold estimation using median absolute deviation (MAD)~\cite{LEYS2013764}, which is robust to long-tailed distributions common in IF data (Fig. \ref{fig:preprocessing-workflow}A-i). 

A single local threshold value per tile may change abruptly across tile boundaries and may not represent the entire tile well. Therefore, initial tile local estimates(Fig.~\ref{fig:preprocessing-workflow} A-i~\emph{top}), are smoothed across the tile grid using a Gaussian kernel weighted by each tile's tissue density (Fig.~\ref{fig:preprocessing-workflow} A-i~\emph{middle}). Tissue density is estimated as the proportion of each tile's MIP above the channel's global threshold, reducing the influence of sparse tiles on the local estimates of densely occupied neighboring tiles. The smoothed thresholds are then interpolated between tile centers to obtain a spatially continuous threshold field (Fig.~\ref{fig:preprocessing-workflow} A-i~\emph{bottom}).
The final threshold at each voxel is $\max(T_{\mathrm{local}}, T_{\mathrm{global}})$, producing the foreground expression mask for each channel. 

\vspace{0.5em}
\noindent\textbf{Filtering.} The thresholded masks may still contain small spurious components. Assuming meaningful biological structures exceed a minimum size relative to the nucleus, we use 3D connected-component labeling and filter out components smaller than a fraction of the detected nuclear diameter. Because nuclear size can vary across the tissue~\cite{yapp_highly_2025}, with nuclei in dense regions usually being smaller than in sparse ones, we use the nuclear MIP to select N regions with varying densities, estimated as the proportion of pixels in the MIP above a high intensity threshold (Fig.~\ref{fig:preprocessing-workflow}A-ii). We then apply Cellpose 3D segmentation~\cite{stringer_cellpose_2021} to these regions and use the median detected nucleus diameter (Fig.~\ref{fig:preprocessing-workflow}A). We empirically found \(N=6\) regions (two each from dense, medium, and sparse tissue) sufficient while limiting inference cost.

To avoid filtering out structures that straddle tile boundaries
, each tile is processed with an overlapping \emph{halo} shared between neighboring tiles. 
We set its size to twice the estimated nuclear size.

\subsection{Multiscale Marker Set Intersections}
\label{sec:dilation}
Using the denoised foreground masks for each channel, BioSET characterizes both overlap and proximity between biomarkers. We progressively expand the detected regions outward and quantify how intersections between marker sets evolve with increasing dilation.

\begin{figure}[!htbp]
    \centering
    \includegraphics[width=\linewidth]{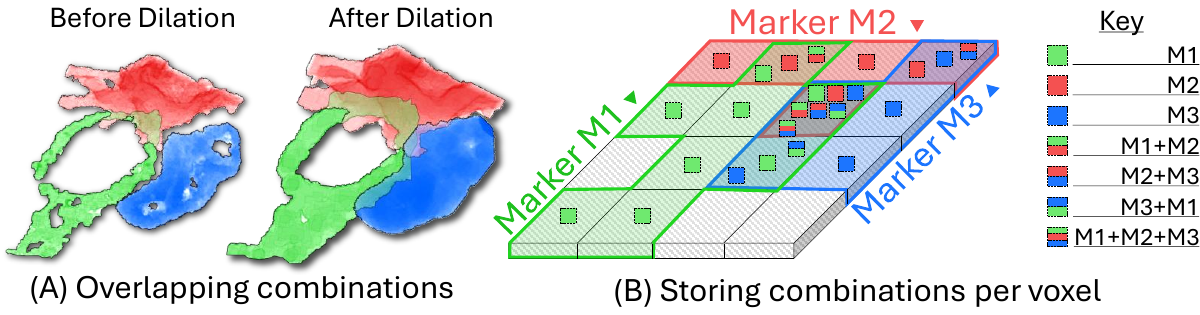}\vspace{-0.5em}
    \caption{Morphological dilation captures nearby biomarker overlaps. \textbf{(A)} Increasing proximal combinations are detected as markers are dilated. \textbf{(B)} Voxel bits encode marker combinations at each dilation.
    }
    \label{fig:overlaps}
    \vspace*{-1.5em}
\end{figure}

\noindent\textbf{Dilating.}
Biomarkers exhibit diverse morphologies and sometimes protrusions bring cells into close proximity even when their bodies remain far, such as in Fig.~\ref{fig:overlaps}. Approximating these regions as spheres~\cite{morth_cell2cell_2025,fathollahian2026congat} can obscure such spatial relationships. We therefore measure proximity by progressively dilating the detected foreground regions, capturing both direct overlap and intersections that emerge as these regions expand (Fig.~\ref{fig:overlaps}A). This incorporates the observed marker shapes into proximity analysis. The Euclidean distance transform is used for dilation as it accounts for anisotropic voxel spacing that often characterizes 3D acquisition, as the Z resolution is usually lower than X and Y.


\begin{figure}[!h]
    \centering
    \includegraphics[width=\linewidth]{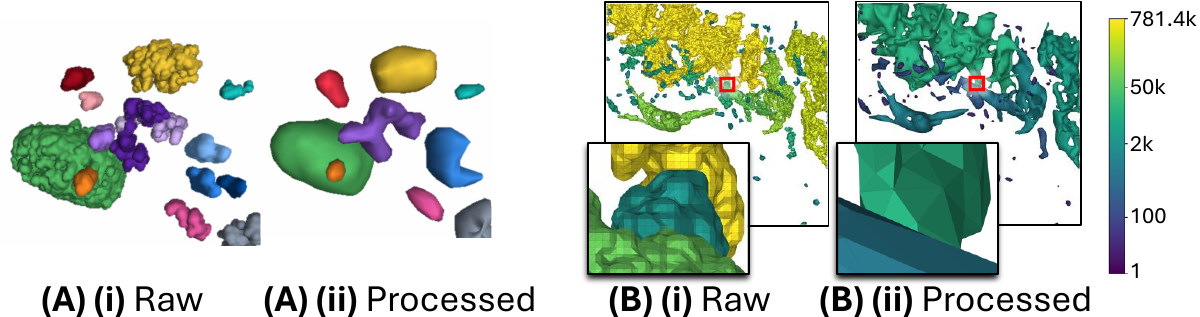}\vspace{-0.5em}
    \caption{Processed surfaces. \textbf{(A)} Randomly colored components show fragmented surfaces merging into unified structures. \textbf{(B)} Coloring components by face count shows reduced mesh complexity after processing.
    }
    \label{fig:mesh}
    \vspace*{-0.5em}
\end{figure}

\begin{figure*}[t]
    \centering
    \includegraphics[width=\textwidth]{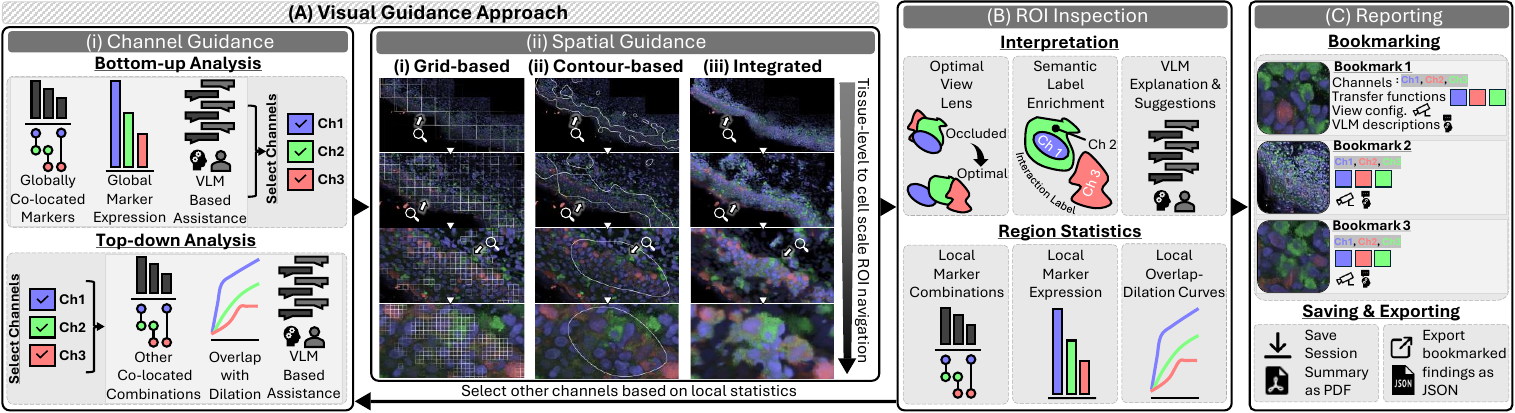}
    \vspace{-2em}
    \caption{The BioSET workflow takes a \textbf{(A)} guided approach, starting with \textbf{(i)} channel selection via bottom-up or top-down analysis, followed by \textbf{(ii)} spatial guidance helping users drill down into ROIs containing these channels.
\textbf{(B)} Inspection methods to enrich and interpret ROIs.
\textbf{(C)} Shareable bookmarks and summaries can be created to support analytical provenance.}
    \label{fig:workflow}
    \vspace*{-2.0em}
\end{figure*}

 \noindent\textbf{Set intersections.} After the data is denoised and masks marking areas of clear protein expression are computed across dilations, we can then find co-localizations as intersections between marker sets. 
 
 Enumerating all possible sets is impractical, since $C$ channels yield $2^C-1$ non-empty subsets. We therefore limit sets to a configurable maximum size $k_{\max}$ (4 by default). To further reduce computation, we invert the problem: instead of testing each marker set against all voxels, we encode the markers active at each voxel as a bitfield (Fig.~\ref{fig:overlaps}B). Since only a small fraction of possible sets actually occur in the tissue, voxels collapse into a much smaller set of observed patterns and their counts. Subsequent analysis therefore scales with the sets present in the data rather than all possible combinations.
 
\vspace{0.5em}
\noindent\textit{Co-localization metrics.} 
For each marker set $S \subseteq \{1,\dots,C\}$ at a fixed radius~$r$ we store the raw
intersection $n_S = \bigl|\bigcap_{c \in S} D_c\bigr|$, where $D_c$ is the dilated mask
of channel~$c$, together with two normalized forms:
\vspace{-0.65em}
\begin{equation}
  \vspace{-0.5em}
  \mathrm{IoU}_S = \frac{n_S}{\bigl|\bigcup_{c \in S} D_c\bigr|},
  \qquad
  \mathrm{OC}_S  = \frac{n_S}{\min_{c \in S} \lvert D_c \rvert}.
  \label{eq:metrics}
\end{equation}
The raw count $n_S$ measures the absolute size of the co-localized region. IoU  (intersection-over-union) normalizes this by the union, reducing the influence of markers that are widely expressed. However, IoU can be low even when a small marker is fully contained within a much larger one. OC (overlap coefficient) captures this containment by normalizing with the size of the smallest marker.

 \subsection{Surface Extraction and Processing}
\label{sec:surfaces}

To enable our hybrid surface \& volumetric rendering approach (Sec.~\ref{sec:hybrid_rendering}), we extract surfaces from the dilated volumes in each tile, using \emph{Flying Edges} (Fig.~\ref{fig:mesh}A,B-i-\emph{Raw}). These surfaces are often fragmented, thus, we use \emph{alpha wrapping} with parameters derived from component diameter to combine nearby fragments into coherent structures (Fig.~\ref{fig:mesh}A). 
For fast rendering, we smooth~\cite{taubin_curve_1995} and simplify~\cite{noauthor_surface_nodate} the meshes (Fig.~\ref{fig:mesh}B).

%% file: 6_visualanalysis.tex

Our visual analytics approach utilizes the processed set hierarchy to visually guide the user to co-localized areas. 
To enable human-in-the-loop analysis, we developed a scalable hybrid multi-volume rendering approach in which we embed marker-based guidance, enriched by semantic explanations and reporting capabilities. 

\subsection{Hybrid Multi-Channel Rendering}
\label{sec:hybrid_rendering}

Due to the terabyte scale of these tissue volumes, BioSET adopts a multiscale rendering approach \textbf{(\task{2}, \task{3})}, leveraging the pyramidal representation (Fig.~\ref{fig:dataset}) to load only the chunks within the viewport, with higher resolution levels fetched as the user zooms in. To reduce repeated data fetches from often out-of-core storage, chunks are cached on device using a least recently used policy. Similarly, surface tiles (Sec.~\ref{sec:surfaces}) are only streamed when visible. Moreover, the surfaces use simplified geometry (random sampling) when the available render time is limited, such as during interaction events, and return to higher detail representations afterward. Volumes are handled similarly: when interactions such as rotation or panning reveal regions whose high-resolution chunks are not yet available, a lower-resolution level is displayed until they are. 


\vspace{0.5em}
\noindent\textbf{Volume Rendering.} Users can view up to 10 channels at once and assign discrete pseudocolor maps to each. 
These mappings define the relationship between voxel intensities and corresponding color and opacity values.
The multi-volume rendering samples the active volumes along each viewing ray and composites the resulting values front-to-back,
ultimately fusing the data into a single, perceptually coherent 3D visualization.

\vspace{0.5em}
\noindent\textbf{Surface Rendering.} 
Protein distributions often exhibit gradual transitions, yielding fuzzy boundaries that make identifying discrete `objects' difficult. Thus, we render surfaces in addition to volume rendering to delineate these boundaries. 
This makes proteins and their complex interactions significantly more identifiable, allowing us to pinpoint precise touchpoints and proximity-based signaling between neighboring units that would otherwise remain obscured. Additionally, the extracted surfaces also function as anchors for label placement (see Sec.~\ref{sec:ROI_guidance}).
%
Users can also choose to visualize surfaces only.


\subsection{Visual Guidance Approach}
\label{sec:ROI_guidance}

BioSET guides the analysis of large tissue data~\textbf{(\task{2}, \task{3})} in two complementary ways:
It visually summarizes and ranks common marker co-localizations as sets~(\task{2}, Fig.~\ref{fig:workflow}A) and spatially leads users to the corresponding ROIs~(\task{3}, Fig.~\ref{fig:workflow}B).

\vspace{0.5em}
\noindent\textbf{Channel Guidance.} Co-localized markers can reveal cellular types, states, and interactions (Fig.~\ref{fig:colocation}). BioSET summarizes these patterns using UpSet plots~\cite{lex_upset_2014} for marker-set intersections, bar plots for overall marker expression after denoising, and line plots for how intersections change with increasing dilation (Fig.~\ref{fig:teaser}C).
Users can switch co-localization metrics (IoU, OC, voxel overlap count; \emph{eqn.}~\ref{eq:metrics}) to emphasize different types of marker expressions in the plots.
\vspace{0.5em}

\noindent\emph{Bottom-up Analysis:} Owing to the highly multiplexed nature of these tissue images, identifying biologically meaningful interactions often requires careful channel selections and inspection of ROIs corresponding to their co-locations. BioSET supports this analysis, with global plots that rank and highlight prominent marker sets and expression patterns. This helps users pick channels for further inspection (Fig.~\ref{fig:workflow} A-i). 

\vspace{0.5em}
\noindent\emph{Top-down Analysis:} By contrast, users may start with a hypothesis in mind and select a specific channel or channel combination to find support in the data. BioSET updates its plots to show associated co-localized marker sets and expression patterns for the channel in focus.

\vspace{0.5em}

\begin{figure}[!t]
    \centering
    \includegraphics[width=\linewidth]{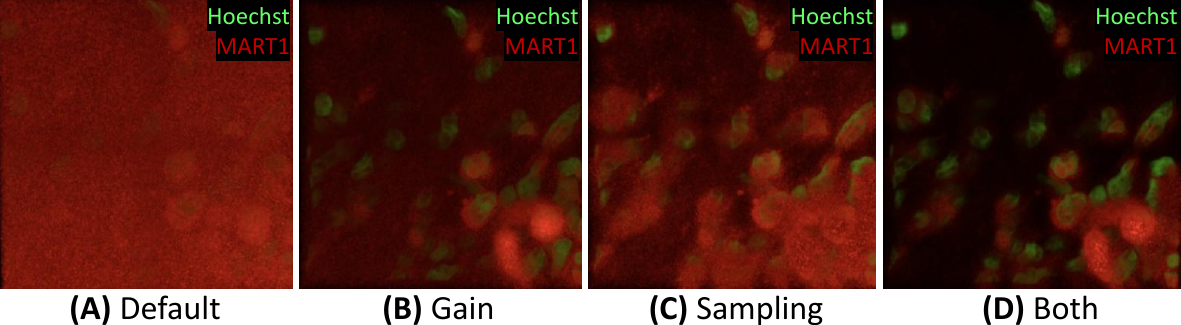}\vspace{-0.5em}
    \caption{Integrated guidance mechanism. \textbf{(A)} Default multi-channel rendering obscures the green channel. \textbf{(B)-(C)} Separately applying methods to highlight co-localizations. \textbf{(D)} Applying both methods.
    }
    \label{fig:rendering}
    \vspace*{-1.5em}
\end{figure}

\noindent\textbf{Spatial Cue-based Guidance.}
While the plots quantify the co-locations, they cannot provide an intuition about the spatial localizations of corresponding ROIs in the tissue. Furthermore, as shown in Fig.~\ref{fig:rendering}A, standard volume rendering alone may not clearly reveal where markers co-localize, especially at zoomed-out tissue scale views where lower resolution levels are used. Moreover, some sparse cellular scale patterns get obscured by downsampling (Fig.~\ref{fig:dataset}), which averages neighboring voxels, making them difficult to detect. 

To provide the necessary spatial context, BioSET introduces three guidance mechanisms embedded directly within the tissue (Fig.~\ref{fig:workflow} A-ii and Fig.~\ref{fig:teaser}B). 
By linking these hierarchically resolving guidance approaches with the zoom level, BioSET effectively guides users from tissue-level structures to the cellular scale ROIs, as shown in Fig.~\ref{fig:workflow} A-ii. Users can select the method they prefer from the options detailed below.

\vspace{0.5em}
\noindent\emph{Grid-based Guidance} uses GPU-instanced grid blocks, whose brightness encodes the co-localization extent within each block for selected markers (Fig.~\ref{fig:teaser}B-ii). We color only the block outlines to minimize occlusion. 

\vspace{0.5em}
\noindent\emph{Contour-Based Guidance} addresses the issue that biological structures are often arbitrarily shaped and might not align well with the binning of the grid. Contours outline highly co-localized regions instead, using marching squares~\cite{lorensen_marching_1987} to extract iso-lines (Fig.~\ref{fig:teaser}B-i), similar to contour maps in geographical visualization.

\vspace{0.5em}
\noindent\emph{Integrated Guidance} provides an alternative to adding visual overlays atop the rendering. This approach sends co-expression information to the GPU as a texture and modifies the volume rendering (Fig.~\ref{fig:teaser}B-iii). During ray compositing, we modulate each sample's color and opacity using marker-set co-localization strength (\emph{gain}).
This brightens highly co-localized regions and dims weaker ones (Fig.~\ref{fig:rendering}B). 
We also vary the sampling density along each ray by adapting the ray-marching step size based on co-localization strength, rendering highly co-localized regions in greater detail while reducing emphasis elsewhere by sparse sampling (Fig.~\ref{fig:rendering}C). 
The integrated guidance combines both techniques (Fig.~\ref{fig:rendering}D).

\vspace{-0.5em}



\vspace{0.5em}
\subsection{ROI Inspection}
\label{sec:optimal_view}

While BioSET's visual guidance helps users navigate the large number of channels and tissue extent to isolate key combinations and their corresponding spatial ROIs (\task{2}, \task{3}), additional modalities support their interpretation and analysis (\task{4}): an optimal-view lens for ROIs inspection, in-scene labels through textual augmentation, and viewport-local plots summarizing marker combinations and regional statistics.

\begin{figure}[!h]
    \centering
    \includegraphics[width=\linewidth]{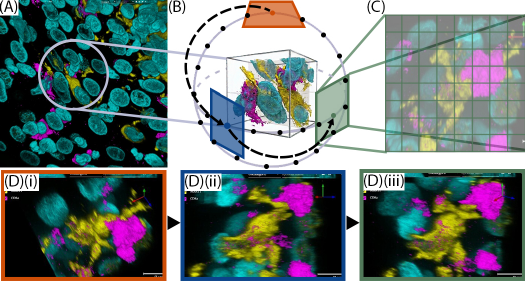}
    \vspace{-4mm}
    \caption{Optimal view selection pipeline: \textbf{(A)} Lens overlay, \textbf{(B)} Camera position sample at 30° intervals, \textbf{(C)} Projection matrix, \textbf{(D)} Top three views ranked by entropy and occlusion-aware criteria.}
    \label{fig:OV}
    \vspace{-1.0em}
\end{figure}

\vspace{0.5em}
\noindent\textbf{Optimal View Lens.} 
Overlapping structures in dense multi-channel tissues frequently obscure information (see Fig.~\ref{fig:rendering}A,~\ref{fig:OV}A).
To understand marker distribution during local inspection, users must therefore manipulate 3D camera views to find viewpoints that reveal multiple markers simultaneously. 
To prevent such costly continuous camera optimization, BioSET provides a lens widget that evaluates a small set of predefined viewpoints, enabling fast interactive exploration.
In contrast to simple entropy-based viewpoint selection approaches that optimize visibility for a single object~\cite{viola2006importance, vazquez_viewpoint_2002}, our approach jointly maximizes viewpoint entropy across all active channels, identifying views that simultaneously reveal the spatial organization of multiple biomarkers.

After the lens is placed over an ROI (Fig.~\ref{fig:OV}A) and its radius is adjusted, the subvolume of each predefined viewpoint is projected onto a grid (Fig.~\ref{fig:OV}C), and scored based on the entropy of channel visibility. 
High-entropy views correspond to viewpoints in which channel visibility is distributed more evenly, making them more suitable for inspecting multi-marker spatial relationships. 
Viewpoints are then ranked and presented to browse during exploration (Fig.~\ref{fig:OV}D). 
For their animated visual exploration, we generate a smooth transition between consecutive optimal views at a fixed spatial resolution along the sphere path~(Fig.~\ref{fig:OV}B), producing continuous motion (Fig.~\ref{fig:OV}D(i-iii)).

\begin{figure}[!t]
    \centering
     \includegraphics[width=0.8\linewidth]{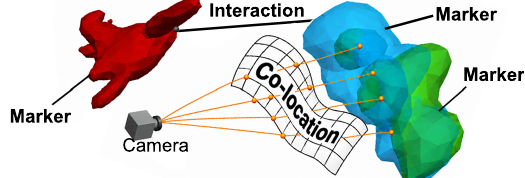}
    \vspace{-1em}
    \caption{Label placement: Co-location labels at channel intersections, interaction labels on connecting lines, and marker labels via leader lines.}
    \vspace{-2.0em}
    \label{fig:label-placement}
    \vspace{-0em}
\end{figure}

\vspace{0.5em}
\noindent\textbf{Semantic Label Enrichment.} 
To help users interpret spatial regions, we integrate text labels that provide semantic explanations of the biological structures
and integrate them directly into the 3D visualization.
The labels are generated using a VLM (Sec.~\ref{sec:vlm}) and are of three types: (i) \emph{marker}, decoding the meaning of biomarker structures themselves, (ii) \emph{co-location}, decoding structures formed through the combination of multiple channels at the same location, such as when different biomarkers combine to define a single cell type, and (iii) \emph{interaction}, decoding proximity-based interactions between channels or groups (Fig. \ref{fig:label-placement}).

We utilize the surfaces from active channels within an ROI to place labels, as shown in Fig. \ref{fig:label-placement}. Connected components from individual channels are treated as biological units and assigned flagpole labels with leader lines (\emph{Marker} labels in Fig.~\ref{fig:label-placement}), to label cellular or subcellular structures contained within larger co-localized regions. Intersections between components of different channels are assigned surface-conforming labels (\emph{Co-location} label in Fig.~\ref{fig:label-placement}), whose shape reinforces their association with the underlying tissue geometry~\cite{ropinski_internal_2007}. Finally, components from different channels that fall within a distance threshold are treated as biological interactions and assigned billboard labels oriented along the line connecting them (\emph{Interaction} label in Fig.~\ref{fig:label-placement}).

To preserve legibility, surface-conforming labels are placed on a scaffold rather than directly on the tissue geometry (Fig.~\ref{fig:label-placement}). For each co-localization site, we create a rectangular grid in the image plane and cast a ray from the camera through each grid point. The nearest intersection with an underlying surface is used to displace the grid towards it, allowing it to conform to the local shape. 
This differs from the scaffold surface approach of Cipriano et al.~\cite{cipriano2008text}, which transforms the entire underlying geometry to create a labeling surface, as our method only modifies the grid the labels are placed on. Labels are then mapped onto this deformed grid by bilinear interpolation. 
To maximize visibility, all label positions update during interaction events to face the viewing direction. To reduce clutter, we randomly select a subset of visible candidates for labeling.

\vspace{0.5em}
\noindent\textbf{Information-based Inspection.} As users focus on specific ROIs, linked plots update interactively with regional statistics (Fig.~\ref{fig:workflow} (B)) and can be filtered to focus the analysis on specific markers.
\subsection{Reporting and Storing of Findings}
\label{sec:reporting}
During dataset exploration, users often encounter multiple ROIs, difficult to track and recall. 
To address this, BioSET provides a bookmarking system that captures these regions as structured visualization snapshots \textbf{(\task{5})} as shown in Fig.~\ref{fig:teaser}E. Each bookmark preserves the full visualization state, including camera, rendering, and channels settings, along with a thumbnail and descriptive VLM annotation (Sec.~\ref{sec:vlm}), which the user can edit. Additionally, optimal views (Sec.~\ref{sec:optimal_view}) for a region can also be stored for provenance and to communicate findings to others~\textbf{(\task{6})}. Bookmarked areas can be exported and shared as JSON file (\task{6}). Users can also generate a PDF report summarizing their session.

\subsection{VLM-assisted Workflow}
\label{sec:vlm}
Inferring the semantic meaning from protein names and marker distributions requires substantial domain knowledge.
Additionally, the large number of channels further complicates top-down analysis by making it difficult to focus on biologically relevant combinations. Building on recent advancements in natural language interaction with AI systems, BioSET incorporates VLM assistance (Fig.~\ref{fig:workflow}, \task{2}--\task{6}). 

A typical VLM-assisted workflow begins with querying the integrated agent for channel selections to start an analysis session (\task{2}, Fig.~\ref{fig:workflow} A-i). The VLM can also help interpret plots and identify patterns that warrant further analysis. Once users navigate to corresponding ROIs (\task{3}), it can support semantic interpretation by suggesting marker meanings and interaction labels that are placed directly in the viewport (\task{3}, Fig.~\ref{fig:workflow}B). Such assistance is demonstrated in Supplementary Sec.~4 (Case Study III), where an expert used VLM suggestions to initiate analysis and interpret ROIs.
Additionally, chatting with the AI agent bootstraps semantic interpretation. 
Finally, VLM assistance supports saving findings for provenance and generating session summaries (\task{4}, \task{5}, \task{6}, Fig.~\ref{fig:workflow}C, Sec.~\ref{sec:reporting}).

Thus, BioSET integrates the VLM in three main ways: \textbf{(i) channel suggestions} (suggest), based on available markers, their biological meanings, and detected expression patterns; \textbf{(ii) explanations} (explain), which provide textual interpretations of plots and regions; and \textbf{(iii) labeling} (label), where the VLM suggests semantic labels for selected markers and their relationships. 

Hallucinations (plausible but inaccurate responses) are a well-known phenomenon in VLMs~\cite{noauthor_survey_nodate}. Thus, their applicability to domain tasks, such as pathology, needs careful consideration and evaluation. BioSET addresses this in two ways. First, for the label task, instead of relying on the VLM to generate label positions, the VLM only generates their semantic meanings. Their positions are determined from actual tissue geometry as discussed in Sec.~\ref{sec:optimal_view}. Second, to improve the semantic accuracy of generated responses, we also conduct an ablation study evaluating how different types of information provided in the prompt affect the VLM's performance (Sec.~\ref{sec:ablation_study}).

%% file: 7_implementation.tex
BioSET is publicly available as an open-source software on GitHub\cite{chahat_BioSET}. 
It is a web tool with a client-server architecture using Trame~\cite{Trame} in server-side rendering mode, where a Python backend performs 3D rendering with VTK~\cite{vtkSoftware} and streams frames to a browser. 
All preprocessing was performed on a workstation with a 16-core AMD Ryzen 9 9950X3D, 96 GB RAM, and a NVIDIA RTX 5090 with 32 GB VRAM, and took about 4~h per dataset. The same setup was used for user and case studies.

%% file: evaluation.tex
We evaluated BioSET through three methods. \textbf{(i) Biological validation (Sec.~\ref{sec:biological_validation})} compares published cancer research findings with BioSET's detected co-localizations and VLM assistance.
\textbf{(ii) User study (Sec.~\ref{sec:userstudy})} evaluates the effectiveness of spatial and channel guidance, and ROI inspection, for domain users.
\textbf{(iii) Case studies (Sec.~\ref{sec:casestudies})} examine how well BioSET supports cancer biologists' workflows and analyses.

%% file: 8_biological_validation.tex

To evaluate if BioSET's preprocessing, its visual analysis approach (Sec.~\ref{sec:visualanalysis}), and VLM assistance (Sec.~\ref{sec:vlm}) align with known biological interpretation, we conduct a comparative evaluation against both the published expert analysis by Yapp et al.~\cite{yapp_highly_2025} and independent expert findings on the same Melanoma data~\cite{nirmal_spatial_2022}. 
We select 11 candidate regions of this tissue, which span from tissue-level overviews to cellular detail, with descriptions from Yapp et al. and/or our experts serving as ground truth. Supplementary materials Sec. 5 describes these regions.

\subsubsection{Consistency with Published Findings} 
We qualitatively assess whether our spatial and channel guidance reflects the previously identified~\cite{yapp_highly_2025} marker distributions and spatial relations. 

\vspace{0.5em}
\noindent\textbf{Procedure.} For each of the 11 regions, we select markers corresponding to ones used by experts in the BioSET interface. We then compare how BioSET's guidance matches up to the expert descriptions (Supplementary Material Sec. 5).

\vspace{0.5em}
\noindent\textbf{Results.}  BioSET recovered most tissue-level findings.
Spatial guidance highlighted patterns consistent with published observations (\emph{A1, A7, AB1}).
The grid map and optimal view lens helped locate immune clusters in \emph{A7}, and contours highlighted relevant regions in \emph{AB1}.
Channel guidance plots complemented these spatial views, showing patterns consistent with limited cell division (\emph{A4}) and sparse FOXP3 signal (\emph{B2}).
However, BioSET was ineffective for "exclusion" relationships, for example, failed to show that FOXP3 missing in immune clusters (\emph{A7}).

\vspace{0.5em}
\noindent\textbf{Conclusion.} These comparisons support BioSET's ability to locate biologically relevant patterns.  

\subsubsection{VLM Ablation Study}
\label{sec:ablation_study}
\begin{figure}[t]
    \centering
    \includegraphics[width=\linewidth]{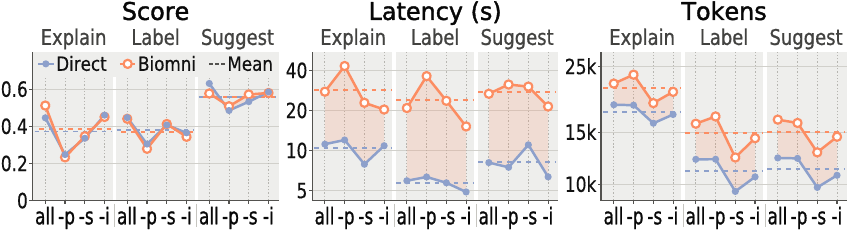}
    \vspace*{-6mm}
\caption{VLM ablation study. Mean scores, latencies \& tokens for Direct and Biomni queries across Explain, Label, and Suggest tasks. \texttt{all} uses the full prompt, \texttt{-p}, \texttt{-s}, and \texttt{-i} exclude palette, statistics, and image information.  
}
    \label{fig:VLM_Ablation}
    \vspace*{-0.5em}
\end{figure}
We conduct an ablation study to evaluate the VLM's ability to capture biological semantics across two axes: \textbf{(1) \emph{Query modality}}, i.e., querying the VLM directly or through Biomni\cite{huang_biomni_2025}, providing additional biomedical tools and datasets.
\textbf{(2) \emph{Prompt information}}, i.e., the inclusion of a viewport image, local statistics (channel intensities, marker combinations, and co-expression extents), and a marker-to-color palette with the user prompt. 
We evaluate the resulting 8 experimental conditions on 30 region-task pairs across the selected regions (10 each for Suggest, Label and Explain), yielding 240 scored responses.


\vspace{0.3em}
\noindent\textbf{Procedure.} For each region, we develop 12--24 rubrics capturing the semantic evidence derived from ground truth.
Positive weights reward correctly captured evidence, negative weights penalize unsupported claims, and the absolute value represents the importance of each criterion. 

We evaluate each VLM response (\emph{Claude Sonnet 4.6}) against its specific rubrics and normalize it to determine how much semantic information it captures.
We use an LLM-as-a-judge~\cite{zheng_judging_2023} (\emph{GPT-5.4-mini}), which scores the responses against the rubrics through the Promptfoo~\cite{noauthor_promptfoocitationcff_nodate} library, resulting in a normalized weighted score~\cite{davoudi2026same}.
Since BioSET depends on interactive use of the agent, we also record response latency, measured from query submission to response generation. Finally, because token usage reflects the cost of VLM assistance, we record total token usage as the sum of input and output tokens.


\vspace{0.5em}
\noindent\textbf{Results.} The VLM is more accurate at intermediate zoom levels, particularly where markers are clearly separated, such as tumor boundaries. Performance was better in regions with tissue architecture (mean 0.55) than in pure immune panels (mean 0.40) possibly because immune markers are sparse 
whereas the tissue architecture presents the VLM with structural context aids. Furthermore, accuracy declines when zooming out obscures local detail or zooming in too far removes surrounding context. Across all trials, mean accuracy in the highest-scoring region is 3.5 times that of the lowest-scoring region. 

For \emph{query modality} (Fig.~\ref{fig:VLM_Ablation}), 
Biomni does not improve semantic accuracy, with identical mean scores of 0.44 across tasks and no significant difference in 120 paired comparisons ($p=0.92$). However, it increases latency (8.2s to 26.7s) and tokens used (13.3k to 17.0k per response).

For \emph{prompt information} (Fig. \ref{fig:VLM_Ablation}), 
the complete-context condition mean score is 0.51. 
Removing the palette, statistics, or image reduces it to 0.34, 0.44, and 0.47, respectively. Paired against the complete-context condition, the palette accounts for a mean drop of 0.17 (p<0.001) and the statistics for 0.07 (p=0.02), making it the most valuable source. The image accounts for 0.04 and is not significant (p=0.17). Withholding the statistics is the least expensive, reducing token usage by 19\% (16.3k to 13.2k) relative to supplying all three sources.

\vspace{0.5em}
\noindent\textbf{Conclusion.} 
These results suggest that supplying the palette and channel statistics along with the viewport image is the most effective combination for BioSET default input setting. Furthermore, while our rubrics and deliberate withholding of information make it difficult for the VLM to satisfy all scoring criteria, the scores indicate that it is not always able to capture all semantic evidence contained in the regions. Thus, confirming the need for visual review by an expert and manual editing.


%% file: 8_user_study.tex
\begin{figure}[t]
    \centering
    \includegraphics[width=\linewidth]{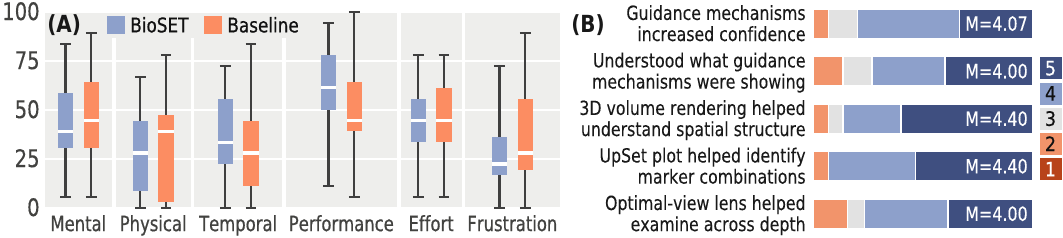}
    \vspace*{-6mm}
    \caption{User study. \textbf{(A)} Raw NASA-TLX comparison between BioSET and Baseline. \textbf{(B)} 5-point Likert-scale feedback on our volume rendering, UpSet plots, guidance mechanisms and lens features.}
    \label{fig:NASA_TLX}
    \vspace*{-2em}
\end{figure}
We conducted a user study to investigate the effectiveness of BioSET's visual guidance approach (Sec.~\ref{sec:ROI_guidance}) and lens (Sec.~\ref{sec:optimal_view}) for domain experts through tasks involving 3D tissue data. The study was conducted in compliance with protocol IRB-FY2026-11696 approved by New York University's Institutional Review Board.

\subsubsection{Study Design} 
\textbf{Conditions.} In a within-subjects user study, participants performed tasks under two conditions: \textbf{(1) \textit{baseline}}, and \textbf{(2) \textit{BioSET}}. The baseline condition reduced BioSET to its core volume rendering controls (channel selection, intensity and color adjustment, and multi-resolution volume rendering). The BioSET condition included the visual analysis features described in Sec.\ref{sec:visualanalysis} (channel and spatial guidance mechanisms, and lens).

\vspace{0.5em}
\noindent\textbf{Tasks.}  The study included two tasks, each using one of two comparable datasets created by dividing a skin cancer tissue dataset into two equal upper and lower halves (Fig. \ref{fig:dataset}). Questions in each task were based on patterns reported in the article \cite{yapp_highly_2025} describing it. 

\begin{enumerate}[
    label=\textbf{Task~\arabic*},
    leftmargin=*,
    align=left,
    itemsep=0em,
    topsep=0em
]

    \item \textbf{\emph{Co-expression Analysis}}: Participants analyzed broad patterns of marker expressions within the tissue. Questions involved estimating, for example, the percentage of tissue showing exhausted immune cell expression. This task aims to determine the effectiveness of BioSET's \emph{channel guidance} mechanisms.

    \item \textbf{\emph{Finding and Inspecting ROIs}}: Participants started from the tissue overview and drilled down to locate as many instances of a target cell type or cell-cell interaction as possible, such as proliferating tumor cells. This task aims to find the effectiveness of BioSET's \emph{spatial guidance} and \emph{ROI inspection} mechanisms.
\end{enumerate}



\vspace{1mm}
Each task had 4 questions, with participants answering 2 questions each under a given condition. To keep specific knowledge about the given tissue type or the marker panel used in this data disparate from participant performance, each question suggested relevant markers and explained their biological meaning (as stated in \cite{yapp_highly_2025}). Conditions and datasets were counterbalanced within and across tasks to mitigate learning effects and account for differences in the complexity of the two datasets, if any. We randomized the guidance mechanism (grid, contour, or integrated) used in each question under the BioSET condition. 

\subsubsection{Participants} 
We recruited 15 participants (8 women, 7 men; mean age 32.9 years, $SD=7.0$) from biomedical analysis and visualization domains, prioritizing those with experience analyzing similar 2D/3D tissue images (mean 2.7 years of experience). Most were familiar with 3D analysis (2 None, 8 Beginner, 4 Intermediate, 1 Advanced). All participants provided informed consent, and none were co-authors or collaborators. 

\subsubsection{Study Procedure} 
Each session lasted for about 75\,min and was conducted online via Zoom, during which participants had access to a hosted instance of BioSET via a URL. 
After providing consent and completing a pre-study questionnaire on demographics and prior experience, participants were given a demo on using BioSET. 
They were then allowed  10\,min hands-on time to familiarize themselves. Both demo and practice session used a dataset excluded from the study tasks. 
Participants then performed the tasks and input their answers into a Google Form. A 5\,min break between tasks (or on request) mitigated fatigue and carryover effects.

\subsubsection{Data Collection} For task 1, we record accuracy and completion time, within the 4\,min time limit per question, ending the task early if the user arrives at their answer before 4\,min have elapsed. For task 2, we record number of instances found and the time to each discovery, ending the question when either greater than 20 instances are found or 4\,min have elapsed. After every condition across tasks, participants completed a raw NASA Task Load Index (NASA-TLX) \cite{hart_development_1988} assessment to compare perceived workload across conditions. After both tasks, they completed a System Usability Scale (SUS) survey \cite{brooke_sus_1995} to rate their overall experience using BioSET. 
Finally, participants provided their responses to 5-point Likert scale feedback questions rating BioSET components. 
They were given the opportunity to provide text feedback and suggestions. 
We also document any notable participant behaviors, interaction patterns or comments observed during the session.

\subsubsection{Results}


\textbf{Analysis Methods.} 
Due to our within-subjects design, all condition comparisons are paired. Due to (\(N = 15\)) participants and because normality could not be verified, we used nonparametric methods for the analysis. Primary condition comparisons used Wilcoxon signed-rank tests
on participant-level means, with matched-pairs rank-biserial
correlations ($r$) as effect sizes. We applied Holm correction
across the six NASA-TLX subscales and used $\alpha=.05$.
For time outcomes, we supplemented paired comparisons with
Kaplan-Meier estimates and participant-stratified log-rank
tests to account for censoring. Trials without a finding
were censored at trial termination. Supplementary models
adjusted for question position and within-participant
dependence: linear mixed models for accuracy and log-duration,
and a Poisson GEE with a log-exposure offset for finding rates.

\vspace{0.5em}
\noindent\textbf{Results.} Participants achieved higher mean accuracy on co-expression
questions with BioSET (78.0\% vs.\ 63.7\%), alongside slightly
shorter completion times. They also reported lower overall
workload ($M=36.3$ vs.\ $40.3$), less frustration and physical
demand, and greater perceived success  (Fig.~\ref{fig:NASA_TLX}A). During ROI exploration,
the median time to first finding was shorter with BioSET
(80.8~s vs.\ 94.3~s), aligning with our goal of guiding users
from tissue-level exploration to ROIs. Participants identified slightly fewer ROIs with
BioSET. One possible explanation is that using inspection
features such as the optimal-view lens required additional
time. A strong practice effect across questions ($p<.001$) indicated that participants became more
efficient at locating their first ROI as they gained experience. No paired comparison between conditions reached significance. Task 1 accuracy came closest, with a large effect ($r=.52$, $p=.078$). A supplementary mixed model that adjusted
for question position supported this, showing a significant BioSET benefit ($p=.031$). Overall NASA-TLX workload (Fig.~\ref{fig:NASA_TLX}A) and Task 2 time to first ROI showed nonsignificant differences favoring BioSET.



Through participants' aggregated 5-point Likert scale responses (Fig.~\ref{fig:NASA_TLX}B), 
they particularly found the volume rendering and the
UpSet plot useful (both $M=4.40/5$). 
Among guidance mechanisms, Grid received the highest ratings ($M=4.27$), followed by Contour ($M=3.53$), and Integrated ($M=2.80$), all out of 5. Contour yielded the highest Task 1 accuracy ($M=.87$), ahead of Integrated
($M=.80$) and Grid ($M=.65$), the shortest mean time to first ROI in Task 2
($M=80.8$~s vs.\ $85.0$~s for Grid and $104.9$~s for Integrated), and the
most ROIs found ($M=15.6$ vs.\ $12.5$ for Grid and $10.8$ for Integrated),
despite being rated below Grid. Integrated was rated lowest and was weakest on most measures. BioSET was categorized~\emph{Good} with  a mean SUS score of 75.8 ($SD=9.5$). 


\subsubsection{Feedback, Comments and Observations} User feedback collected on the study helps understand the ratings distribution across the three spatial guidance mechanisms. Participant P1 commented, ``\emph{The integrated option is too faint and it would be helpful to have an example in the tutorial for it at a boundary between two regions of interest}'', suggesting that changing the rendering itself makes it hard to understand which regions of the tissue are being highlighted, and which are just naturally bright to begin with. Participant P3 commented, ``\emph{I found the integrated view rather confusing because the intensity seems to be used for different things}'', which again suggests that using intensity for both the volumetric transfer function, as well as, ROI (de-)emphasis makes it hard to interpret. 
This evidence is also partially supported by Jessup et al. in Scope2Screen \cite{jessup_scope2screen_2022}, where domain experts preferred an unaltered tissue context. Other noteworthy interactions include how under baseline, participants mainly found depthwise ROIs at tissue edges, whereas, BioSET's lens also enabled findings from interior regions.

%% file: 9_case_studies.tex
We evaluated BioSET through case studies conducted with domain experts, all of whom are co-authors. Two are presented here, while the others are in the supplementary materials. 

\vspace{0.5em}
\noindent\textbf{Setup.} The case studies were conducted in 1-1.5 hour long sessions on Zoom. After a brief demonstration, the experts investigated a dataset to find biologically meaningful patterns in a pair-analytics setting\cite{arias-hernandez_pair_2011}, directing the analysis while we operated BioSET.


\begin{figure}[t]
    \centering
    \includegraphics[width=\linewidth]{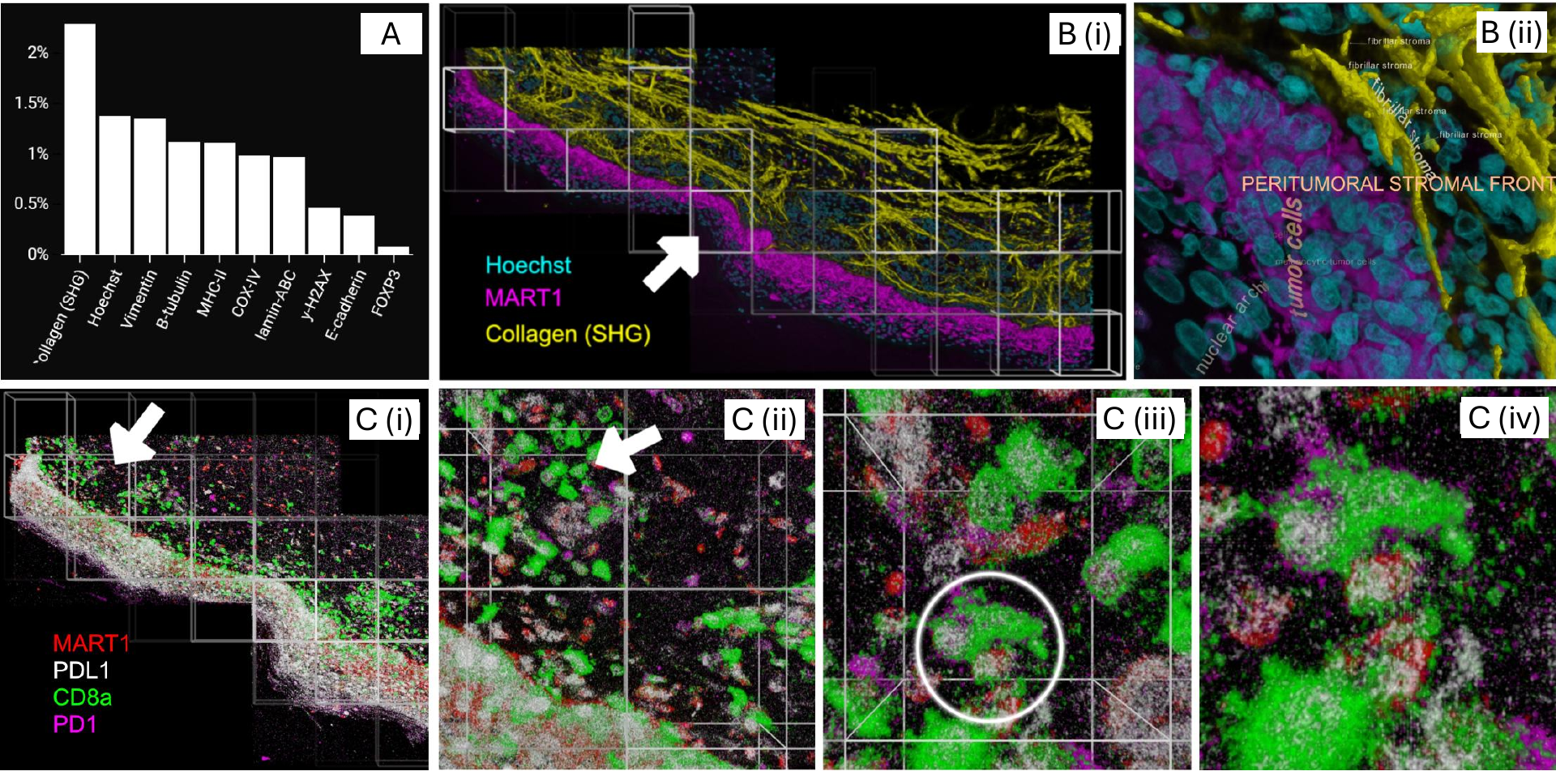}
    \vspace*{-6mm}
    \caption{Case Study I on Melanoma-\textit{in-situ}: \textbf{(A)} Marker coverage bar plot, \textbf{(B)} (i)-(ii) Collagen and tumor marker (MART1) co-localization and drilling down into a labeled region of interest, \textbf{(C)} (i)-(iv) Guidance to a checkpoint exhausted T cell using the hierarchical grid map.}
    \label{fig:case_study_1}
    \vspace{-1.5em}
\end{figure}

\subsubsection{Study I: Collagen Remodeling and Immune Interaction} 
\label{cs1}
This case study examines how tumors restructure the collagen around them, and deactivate nearby immune cells to resist immunotherapy. 

\noindent\textbf{Participants.} AR and ASz; who specialize in 3D microscopy and single-cell resolution technologies. 

\vspace{0.3em}
\noindent\textbf{Dataset.} \textbf{Melanoma-\textit{in-situ}} (MIS) 3D CyCIF from skin tissue \cite{nirmal_spatial_2022}, \mbox{$194 \times 5{,}508 \times 10{,}908$} voxels, 70 channels, 6 resolutions, $\sim$\mbox{$1.6$\,TB}.

\vspace{0.3em}
\noindent\textbf{Analysis.} The expert began by examining the marker coverage bar chart (Fig.~\ref{fig:case_study_1}A), that drew their attention to Collagen, 
marker found outside cells whose extent and spatial arrangement can indicate tumor aggressiveness. \cite{song_collagen_2022} To investigate this further, we activated the Collagen (SHG) channel alongside MART1 (a melanoma tumor marker) and Hoechst (a nuclear stain), and used the grid-based guidance to identify regions where collagen and tumor signals co-localized (Fig.~\ref{fig:case_study_1}B-i). 
We selected one region (\emph{arrow}, Fig.~\ref{fig:case_study_1}B-i) and drilled down with hybrid volume and surface rendering to see clear boundaries of the extracted structures (Fig.~\ref{fig:case_study_1}B-ii). 
Invoking the LLM-assisted labeling identified a ``Peritumoral Stromal Front'', at the boundary of collagen and tumor cells. The expert found the label plausible and accurately placed where tumor invasion appeared to disrupt normally well-organized collagen.

At the expert’s suggestion, the analysis shifted toward immune checkpoint interactions, through which tumor cells deactivate immune cells that might kill them (Fig. \ref{fig:case_study_1}C). \cite{tang_role_2022} CD8a indicates cytotoxic T cells (immune cell type), while PD1 expression indicates that these cells are exhausted (deactivated). This exhaustion is driven by PDL1 on neighboring MART1-positive tumor cells. To investigate, we visualized PD1 and PDL1 alongside CD8a (immune cells) and MART1 (tumor cells), used grid guidance to locate their co-localization, and selected one tile as our region of interest (Fig.~\ref{fig:case_study_1}C-i). 

The grid guidance helped drill down into 
a small subregion where overlapping signals were concentrated (Fig.~\ref{fig:case_study_1}C-ii,iii). We used extracted surfaces and the optimal-view feature to inspect a cell cluster showing the expected pattern. Although widespread PDL1 made individual cells difficult to resolve, the expert found the markers’ spatial co-occurrence consistent with an immune-suppressive niche. 

\subsubsection{Study II: Immune Cell Suppression} 
\label{sec:case_study_2}

This case study examines immune-cell neighborhoods and markers associated with regulation and suppression of immune activity. 

\vspace{0.3em}
\noindent\textbf{Participants.} ASh and AJ; who specialize in cancer biology, particularly ovarian and related cancers, including the fallopian tube. 

\vspace{0.3em}
\noindent\textbf{Dataset.} \textbf{Serous Tubal Intraepithelial Carcinoma} (STIC) 3D CyCIF from fallopian tube \cite{kader_multimodal_2025}, \mbox{$102 \times 8{,}175 \times 12{,}250$} voxels, 52 channels, 8 resolutions, $\sim$\mbox{$1.06$\,TB}.

\begin{figure}[t]
    \centering
    \includegraphics[width=\linewidth]{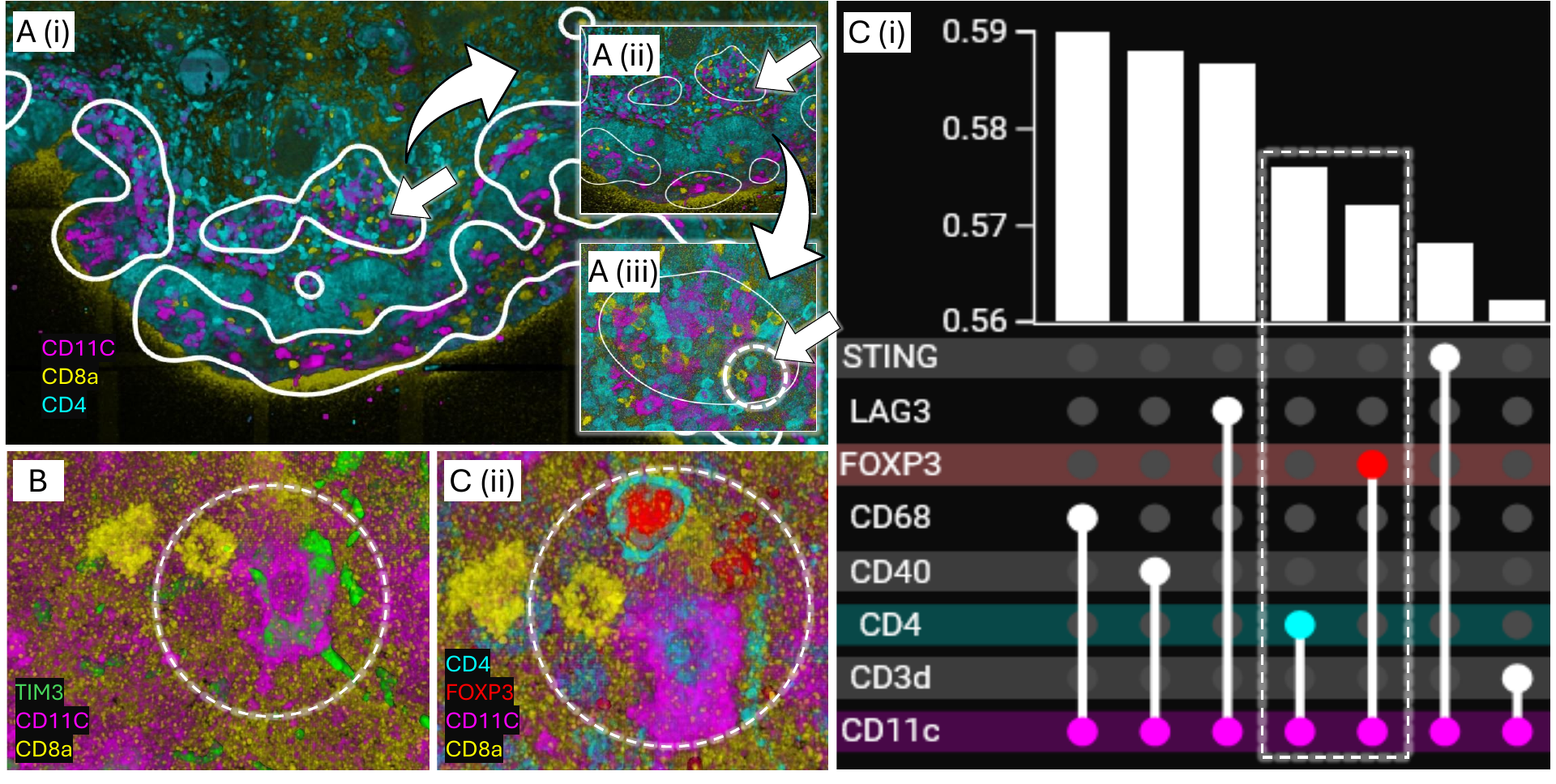}
    \vspace*{-6mm}
    \caption{Case Study II on Serous Tubal Intraepithelial Carcinoma. \textbf{(A)} Guidance to an ROI rich in immune cells. \textbf{(B)} Surface rendering highlights TIM3, a marker associated with immune suppression. \textbf{(C)(i)} The UpSet plot guides the selection of marker combinations for \textbf{(ii)} closer inspection.}
    \label{fig:case_study_2}
    \vspace{-1.5em}
\end{figure}

\vspace{0.3em}
\noindent\textbf{Analysis.} The experts began by examining where immune cells concentrated within the tissue. They suggested activating markers that help distinguish immune cells (CD4, CD11c, and CD8a), and used contour-based guidance to drill down into an ROI containing them (Fig. \ref{fig:case_study_2}A). Here, they identified a cytotoxic T cell (CD8a), which can kill cancer cells, near an antigen-presenting cell (CD11c positive) (Fig. \ref{fig:case_study_2}A-iii) that helps T cells recognize potential threats. Their proximity motivated closer examination of markers associated with immune activity.

The regional marker coverage bar plot drew the experts' attention to TIM3, a receptor that can contribute to immune suppression. Enabling this channel revealed widespread background signal, so we switched to surface rendering to inspect its distribution alongside the CD8a and CD11c volumes (Fig. \ref{fig:case_study_2}B). The experts identified TIM3 staining in the antigen-presenting cell next to the cytotoxic T cell 
and interpreted this pattern as consistent with potentially immunosuppressive activity.

Next, we examined the UpSet plot, where a prominent co-expression between CD11c and FOXP3 prompted further investigation (Fig. \ref{fig:case_study_2}C-i). FOXP3 identifies regulatory T cells, which limit immune responses.
By activating FOXP3, the expert identified a rounded staining structure (Fig. \ref{fig:case_study_2}C-ii). A further association between CD4 and CD11c in the UpSet plot induced us to investigate whether the FOXP3-positive cell also expressed CD4.
Switching to surface rendering~(Fig. \ref{fig:case_study_2}C-ii) clearly revealed CD4 expression around the cell exterior and FOXP3 within its nucleus, a pattern the experts recognized as consistent with a regulatory T-cell phenotype.
Together, these observations suggested to the experts that this neighborhood was suppressing the cytotoxic T cell's activity.

%% file: 9_limitations.tex
While our preprocessing is robust to autofluorescent background noise, it assumes that channel expressions are correct. As our collaborators noted, biomarkers may bind to unintended proteins, 
which experts can identify through differences in expected and expressed morphologies. Future work will add quality control to detect such artifacts.

Users also suggested additional means to quantify meaningful cellular interactions beyond the detection of strongly co-localized or neighboring markers, for example, geometrical and morphological features. 
Bottom-up, data-driven representation learning techniques could further help distill relevant features missed by predefined statistics. 

Finally, we aim to explore view-dependent shaders, such as Fresnel shading, to better display the layers of the cell. By enhancing edge definition and depth perception, these shaders can reduce occlusion and give a more intuitive view of overlapping cellular structures.